\documentclass[11pt]{article}

\usepackage[T1]{fontenc}
\usepackage[margin=1in]{geometry}
\usepackage{microtype}
\usepackage{graphicx}
\usepackage{subcaption}
\usepackage{authblk}
\usepackage[round,authoryear]{natbib} 
\usepackage[hidelinks]{hyperref}

\title{Developing Baseline Training for Responsible AI-Assisted Coding at the HEP Software Foundation}

\author[1]{Claire Antel}
\author[2]{Aashirvad Bajpai}
\author[3]{Quinn Campagna}
\author[4]{Arghya Chattopadhyay}
\author[5]{Caterina Doglioni}
\author[6]{Michel Hernandez Villanueva%
  \thanks{Corresponding author: \href{mailto:mhernande1@bnl.gov}{mhernande1@bnl.gov}}}
\author[7]{Alexander Moreno Briceño}
\author[8]{Andres Rios-Tascon}
\author[4]{Richa Sharma}

\affil[1]{Experimental Physics Department, European Organization for Nuclear Research (CERN), Geneva, Switzerland}
\affil[2]{School of Computer Engineering, Manipal Academy of Higher Education, Manipal, India}
\affil[3]{Department of Physics and Astronomy, University of Mississippi, Oxford, MS, United States}
\affil[4]{Department of Physics, University of Puerto Rico at Mayag\"uez, Mayag\"uez, PR, United States}
\affil[5]{Department of Physics and Astronomy, University of Manchester, Manchester, United Kingdom}
\affil[6]{Physics Division, Brookhaven National Laboratory, Upton, NY, United States}
\affil[7]{Department of Physics, Universidad Antonio Nari\~no, Ibagué, Colombia}
\affil[8]{Research Computing, Princeton University, Princeton, NJ, United States}

\date{} 

\begin{document}
\maketitle

\begin{abstract}

Artificial Intelligence (AI)-assisted software development is rapidly changing how code is written and reviewed. High Energy Physics (HEP) and Nuclear Physics (NP) can benefit from productivity gains similar to those seen in industry, particularly in rapid prototyping, modernization of legacy code, and documentation. However, large adoption of AI tools in scientific software presents challenges that differ substantially from those of industrial applications, driven by the strong requirement of scientific correctness that frequently requires domain expertise. 
Addressing the potential benefits and challenges stemming from AI adoption requires substantial effort to develop training materials for a shifting scientific software landscape. This paper describes the ongoing effort by the HEP Software Foundation to identify training needs for responsible AI-assisted coding in HEP and NP communities. We present findings from a survey circulated among experimental collaborations, and propose the basis for developing hands-on, experiment agnostic and reusable training material. We conclude that AI-assisted coding should be integrated into the existing HEP and NP software training ecosystem, and that future training should prioritize fundamentals, human review and outcome-based evaluation.

\end{abstract}

\section{Introduction}

The HEP Software Foundation (HSF) Training Group has spent years building open, community-maintained lessons that bring new researchers into the High Energy Physics (HEP) and Nuclear Physics (NP) community software ecosystem~\citep{Malik:2021lgv}. In this paper, we describe a new HSF effort to identify training needs for responsible AI-assisted coding and to build hands-on, experiment-agnostic material that can be reused. 

Over the past few years, AI-assisted coding tools have become everyday parts of software development. Chat interfaces, terminal-based coding agents and AI-enabled development environments can now write, refactor, test and document code from natural-language instructions. In the 2025 Stack Overflow Developer Survey, 84\% of respondents reported using or planning to use AI tools in their development process~\citep{stackoverflow2025}, and Google reported that more than a quarter of its new code was generated by AI and then reviewed by engineers~\citep{google2024q3}. Controlled studies show large speedups on well-defined tasks~\citep{peng2023copilot}. However, experienced developers working in large, mature codebases were measured to be slower with AI assistance, even though they believed they were faster~\citep{becker2025metr}. Users of AI assistants have also been found to write less secure code while being more confident in it~\citep{perry2023insecure}. 

HEP and NP could see real gains, for example in rapid prototyping, modernizing legacy code, writing documentation, and helping newcomers find their way through large experiment frameworks. But scientific software is not industrial software. For HEP and NP code, compiling and passing generic tests is not enough. It also has to give physically correct results, and judging that often takes domain expertise that is scarce. HEP and NP software and data must also stay usable for decades~\citep{DPHEP:2026udx, HEPSoftwareFoundation:2025irs}, while much of the code is written by students and early-career researchers on short appointments~\citep{hsf2019roadmap}. These conditions change what researchers need to learn. As code generation gets cheaper, the key skills move toward reviewing generated changes, checking scientific correctness, catching silent failures, and keeping full responsibility for the results.
Furthermore, the values of the scientific field go well beyond the scientific results it produces. The greatest value, particularly for experimental HEP and NP, is in training the next generation of young people pursuing careers in technology and science. One of the challenges of adapting to the AI landscape is determining which skills are considered transferable in an AI-dominated era, and how to teach those skills when reliance on AI tools risks offloading learning and thinking.
This paper reviews the characteristics of HEP and NP software that matter for AI adoption and describes how responsible AI-assisted coding can be integrated into the existing HSF training ecosystem. It presents preliminary results from a community survey of 130 researchers across experimental collaborations, as well as the outcome of a series of forum discussions on raising awareness of the responsibilities of using agentic AI in research software, and proposes design principles and open challenges for developing the corresponding training material.

\section{Distinctive Characteristics of HEP/NP Software}
\label{sec:hepsoftware}
HEP and NP experiments produce large datasets that must remain accessible and usable for decades~\citep{DPHEP:2026udx}. Historical datasets, like the ones produced by the Large Electron Positron Collider at CERN, are still used for scientific and educational value long after the end of data taking~\citep{Zhang:2025nlf}. Similarly, current experiments are preparing to keep data, metadata and software tools usable over long timescales. 

Experiment-specific frameworks contain decades of accumulated expertise and experiment-specific conventions, often combining modern libraries with interfaces to long-lived software codebases like Monte Carlo event generators~\citep{vanBeekveld:2026uxl}, analysis frameworks like ROOT~\citep{ROOT_NIMA_1997}, and detector-simulation toolkits like Geant4~\citep{GEANT4:2002zbu}. AI tools trained predominantly on publicly available general-purpose or industrial code may have limited exposure to these environments, and therefore lack the context of decisions taken during the design of HEP and NP software.

In many cases, scientific software failures cannot be detected only through syntax checks or generic unit tests. Determining whether an event-selection procedure is valid, whether a statistical model is appropriate, or whether a change preserves the intended physics frequently requires specialized expertise. Consequently, rapid generation of code does not necessarily translate to increased scientific productivity. The limiting resource is instead the capacity of experts to review and validate changes. AI-assisted workflows must therefore be designed around scarce domain expertise.

A substantial fraction of HEP and NP software is written and maintained by graduate students and postdoctoral researchers. These developers may contribute intensively for two to four years before moving to another project or leaving the field. Consequently, onboarding, documentation, and knowledge transfer are essential within experimental collaborations. AI assistance could reduce the time needed for newcomers to become productive. However, it could also allow inexperienced developers to make large changes before they understand the scientific assumptions of a codebase. The combination of powerful code generation and rapid personnel turnover increases the importance of structured onboarding and mentoring.

\section{The HSF Training Activity}
\label{sec:hsftrainingactivity}
The HSF Training activity started in 2019, building on the training and careers chapter of the HSF Community White Paper~\citep{Berzano:2018xaa}. That chapter identified software skills as essential to the long-term success of HEP and NP, and noted that these skills are rarely taught in formal physics education~\citep{Malik:2021lgv}. The activity brings together the training efforts of experiments, laboratories and projects such as IRIS-HEP,\footnote{\url{https://iris-hep.org}} FIRST-HEP~\citep{2018nsf1829707M} and The
Carpentries~\citep{Wilson:2014swc}. Its goal is a shared, experiment-agnostic curriculum that any collaboration can reuse instead of developing its own. The curriculum is published through the HSF Training Center~\citep{rios_tascon_2026_24690658} as open lessons in the Carpentries format, maintained on GitHub, and improved by the community through issues and pull requests. Modules cover the Unix shell, version control with Git, Python and scientific Python, ROOT, C++, containers with Docker, continuous
integration, workflow management with Snakemake~\citep{Molder:2021snakemake}, and machine learning. Many lessons come with recorded video tutorials for self-paced learning. Since 2021, introductory software events for new researchers have been organized approximately three times per year. A typical event includes two days covering Bash and Python fundamentals, followed by a third day focused on HEP-specific software such as ROOT and Scikit-HEP~\citep{Rodrigues:2020syo}. The events depend on a large volunteer community of instructors and mentors, many of them early-career researchers who first came as participants. Programs such as the HSF Training encourage this path from learner to trainer, which keeps the instructor pool
renewing despite the high personnel turnover described in
Section~\ref{sec:hepsoftware}. Altogether, HSF and IRIS-HEP training events have reached more than 4000 participants worldwide. This existing infrastructure of maintained lessons, regular events and an active instructor community provides a natural vehicle for introducing responsible AI-assisted coding, as discussed in the following section.

\section{Integrating AI into the Existing HEP and NP Training Ecosystem}

HEP and NP already has a mature, layered training ecosystem~\citep{Malik:2021lgv}. Researchers commonly begin with university courses, following with introductory training in Python, Unix shells, and version control, as the one described in section~\ref{sec:hsftrainingactivity}. 
They then encounter domain-specific tools such as scientific Python packages, workflow managers, and experiment frameworks. More advanced developer training is provided by initiatives and schools such as the CERN School of Computing,\footnote{\url{https://csc.web.cern.ch}} CoDaS-HEP\footnote{\url{https://codas-hep.org/}} and related U.S. programs, European research-software initiatives, and experiment-specific schools.

The central principle of the proposed training effort is that AI assistance does not remove the need to learn programming and software-engineering fundamentals, but rather adds the need to learn new tools. 
The reasons are shown in several studies from industry and software engineering:  
\begin{itemize}
\item Students who already know how to write software use AI more effectively, while students who do not run the risks of AI perpetuating or intensifying their difficulties  \citep{Prather2024WideningGap}. 
\item AI-enhanced productivity does not translate into competencies if it does not include cognitive engagement, especially if the users have not been taught how to use AI \citep{Shen2026SkillFormation, Anthropic2026CodingSkills}. 
\item Critical thinking and a strong basis for evaluating AI-generated code is still needed, especially when it is easy to delegate to AI \citep{Lee2025CriticalThinking,Druskat2026RSEGenAI}.
\item Domain-specific expertise in HEP and NP needs to be coupled with specialized experience and expertise in software developing for HEP and NP; there is a ``Gen AI" wall where AI does not reduce the gap between experts and non-experts. A parallel can be made in HEP/NP, especially when writing specialised, production-grade software (e.g. reconstruction, trigger) \citep{Vendraminelli2025GenAIWall}.
\item Tools for AI assistance are not accessible to everyone and may not remain as accessible in the future. Derisking this possibility requires teaching use of these tools as enhancers rather than enablers  \citep{Bastani2025Guardrails}.
\end{itemize}

This principle of adding skills with new tools rather than removing skills with existing ones will be implemented by introducing responsible use of generative AI for coding during software-basics courses, expanded through domain-specific examples, and reinforced in advanced developer and mentor training.

This model has several advantages. First, it presents AI-assisted development as one component of good software practice rather than as a substitute for it. Second, it allows guidance to be connected to topics that instructors and mentors in the HSF already understand. Third, it uses the existing instructor communities and delivery mechanisms, like established training events.

The effort follows an iterative process based on the stages of analysis, design, development, implementation, and evaluation. Similar models are used in instructional design and “train-the-trainer” programs.

\begin{itemize}
\item Analyze: Identify the audience, desired competencies, and gaps in current knowledge.
\item Design: Define learning objectives, topics, and assessment methods.
\item Develop: Produce open, reusable lessons with an environment setup.
\item Implement: Deliver the material through HEP and NP training events.
\item Evaluate: Measure learning, collect feedback, identify effectiveness, and revise the material.
\end{itemize}

At the time of writing, the effort is primarily in the analysis and design stage. The immediate objectives are to identify community needs, inventory existing material, and establish a shared set of learning outcomes.

\section{Community Needs}

A survey was developed to assess the needs of the HEP and NP community related to training in AI-assisted coding. We compile questions on what collaborations currently provide for AI-assisted coding, which tools are already being used, what difficulties researchers encounter, and which topics should be prioritized in the context of developing training material. 

\begin{figure}[h!]
\centering
\begin{minipage}[c]{0.49\textwidth}
  \centering
  \textbf{(A)}\\[2pt]
  \includegraphics[width=\linewidth]{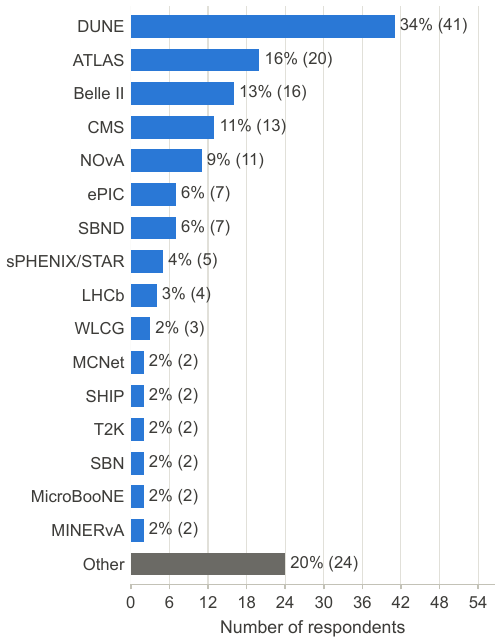}
\end{minipage}\hfill
\begin{minipage}[c]{0.49\textwidth}
  \centering
  \textbf{(B)}\\[2pt]
  \includegraphics[width=\linewidth]{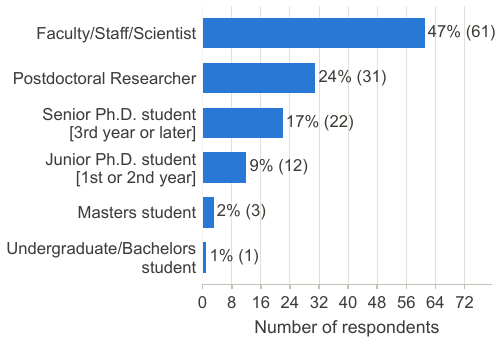}
\end{minipage}
\caption{Survey respondents (N = 130). \textbf{(A)} Experimental collaboration. \textbf{(B)} Position / academic level.}
\label{fig:position}
\end{figure}

The survey was circulated among documentation and training coordinators within experimental collaborations, intended to be filled by individuals. The results presented here are preliminary and focus on 130 individual responses available at the time of analysis. Respondents were weighted toward faculty, staff, postdoctoral researchers, mentors, and code maintainers, as shown in Figure~\ref{fig:position}. The results should therefore be interpreted as an initial needs assessment from the point of view of the most experienced workforce within HEP and NP. 

\subsection{Availability of existing material}

Approximately half of respondents reported that their collaboration did not provide guidance on AI-assisted coding. Roughly one quarter did not know whether such guidance existed, and 22\% reported that guidance was available. 

Although guidance remains fragmented, several relevant resources within the community were identified. Examples included AI resources developed at DESY (internal only), CERN~\citep{di_meglio_2026_r9fk2-bcp56}, the DUNE AI/ML Forum, and the European Virtual Institute for Research Software Excellence (EVERSE)~\citep{rioja_2026_22231623}; activities, tools and tutorials associated with the Electron–Ion Collider community~\citep{Prozorov_Generative_AI_for}; and detailed AI-instruction or “skills” documentation from Mu2e~\citep{mu2e_aitools}. These resources should be inventoried, credited, and evaluated as the basis for a common curriculum rather than duplicated independently, together with other community resources (e.g. from the Institute of Research Software ~\citep{InstResearchSoftware2026} or from the University of Southampton ~\citep{Broadbent2026CodingWithAI}). 

Respondents also suggested that open datasets and shared analysis facilities could support realistic demonstrations.

\subsection{Priority topics}

\begin{figure}[h!]
\begin{center}
\includegraphics[width=0.9\textwidth]{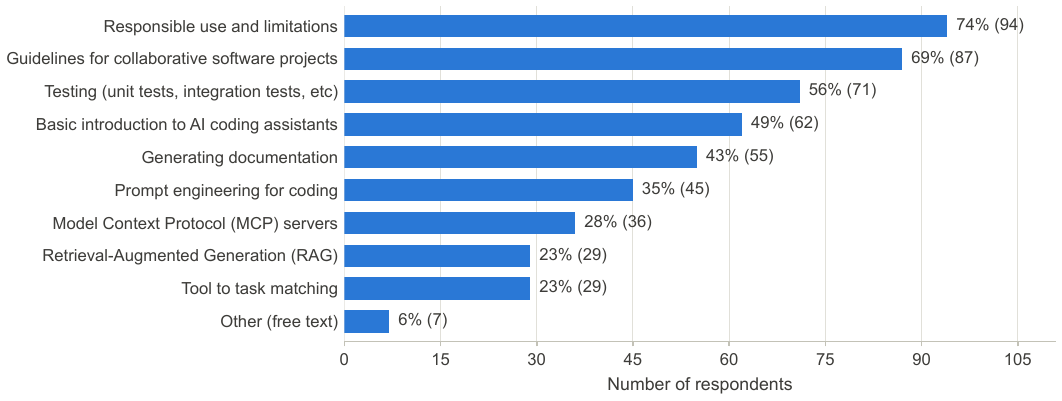}
\end{center}
\caption{Main needs regarding AI-assisted coding. Multiple answers were allowed.}
\label{fig:needs}
\end{figure}

The highest-priority topic was responsible use and the limitations of AI systems. This ranked ahead of many tool-specific technical topics as shown in Figure~\ref{fig:needs}, and suggests that respondents, many of whom were mentors or maintainers, are concerned about how AI tools are used, not only whether researchers can operate them.

Another common topic that appeared was a desire for guidelines relating to the use of AI in collaborative projects. HEP and NP software is commonly developed in large, distributed collaborations, and therefore generated code must comply with project conventions. In addition, some repositories, datasets, detector descriptions, and analysis details may be private or embargoed. Sending such information to external AI services can create privacy, security, intellectual-property, or collaboration-policy risks.

Other priorities included testing and validation of generated code, sandboxed execution environments, and generation of documentation. More specialized methods, including the Model Context Protocol and Retrieval-Augmented Generation, attracted less general interest, suggesting that these topics may be more appropriate for intermediate-level modules than for a common introductory curriculum.

\subsection{Tools and access}

\begin{figure}[h!]
\begin{center}
\includegraphics[width=0.9\textwidth]{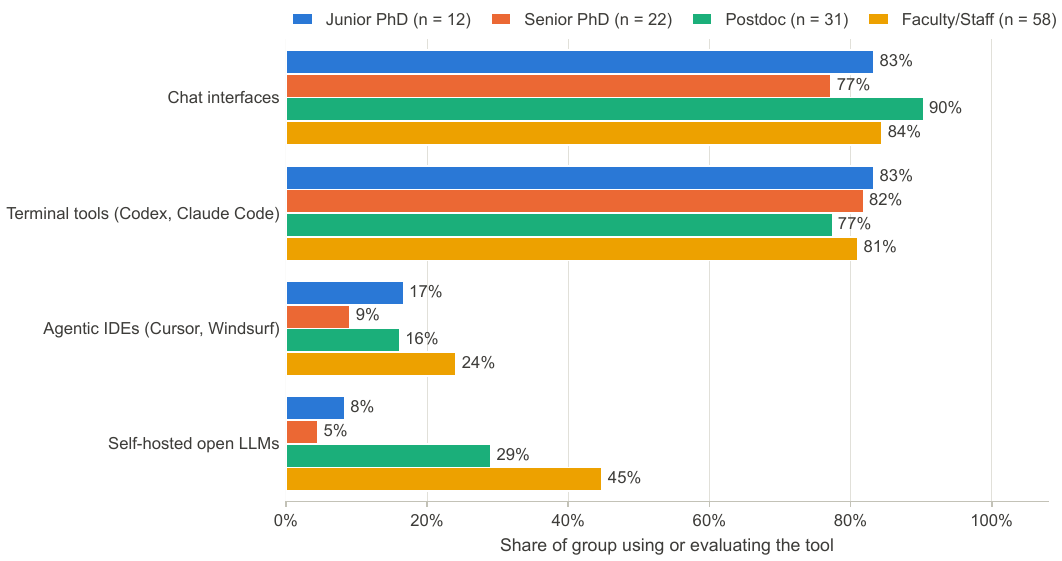}
\end{center}
\caption{AI coding tools used or being evaluated, by career stage. Bars give the share of respondents in each career stage selecting each tool category. Multiple answers were allowed.}
\label{fig:tools_by_career}
\end{figure}

When assessing what tools are currently in use, chat-based interfaces were the most commonly reported tools, likely because they are easy to access and offer free service tiers. Commercial terminal-based coding assistants were also widely used. Fewer respondents reported using self-hosted, open-weight models, potentially because of hardware requirements at individual level, and a slow deployment within institutional resources. Figure~\ref{fig:tools_by_career} illustrates that self-hosted models are explored mostly by postdocs and faculty/staff. 

The most frequently cited practical limitations are the absence of institutional licenses and concerns about privacy. Unequal access may affect both research productivity and the training activity. A training curriculum cannot assume that every learner has an account for the same commercial service.

\subsection{Principal concerns}

\begin{figure}[h!]
\begin{center}
\includegraphics[width=0.9\textwidth]{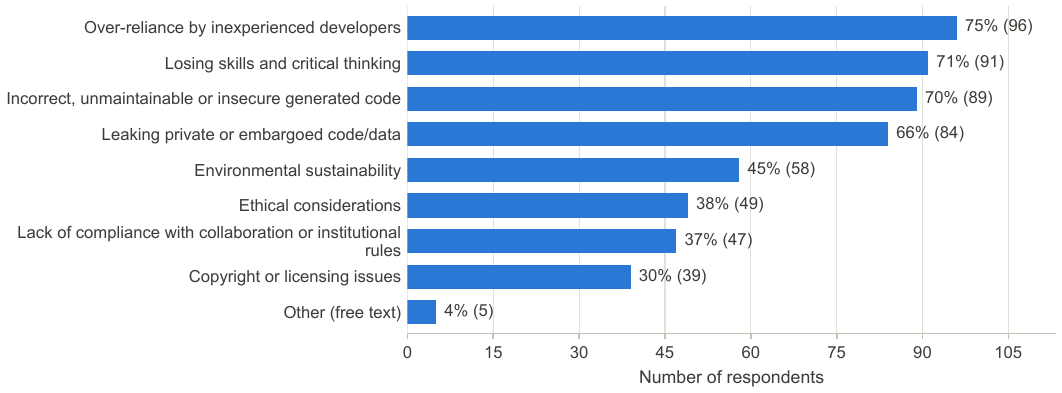}
\end{center}
\caption{Main concerns about AI-assisted coding. Multiple answers were allowed.}
\label{fig:concerns}
\end{figure}

The leading concern was over-reliance on AI by inexperienced developers, as shown in Figure~\ref{fig:concerns}. Loss of skills and critical thinking ranked closely behind. Respondents also expressed substantial concern about incorrect, insecure, or unmaintainable generated code and about the exposure of private or embargoed code and data. Environmental sustainability was identified by a smaller but meaningful group of respondents and should be considered when selecting tools and designing compute-intensive exercises.

\section{The HSF Forum on Responsible AI-assisted coding}

A series of forum discussions were held, featuring topics that aimed to raise awareness on the need for responsible use of generative AI for coding.
In total, the series hosted three forum discussions\footnote{Responsible AI-assisted coding and common training aspects, \url{https://indico.cern.ch/event/1705480/}}, a seminar talk on ``Assessing sustainability costs of large-scale data in frontier AI",\footnote{Assessing sustainability costs of large-scale data in frontier AI, \url{https://indico.cern.ch/event/1689368/}} covering security guidelines and legal considerations, the environmental impact of hyperscale data centers for frontier AI, and equal access. The forum discussions hosted a roundtable of institutes from across the globe (United States, Europe and China) to discuss institutional initiatives to provide access to LLM resources to all staff and students for research. The efforts presented ranged from development of platforms for on-premise hosting, optimising the performance of local LLMs with knowledge bases and better harnesses, and negotiations with commercial providers. Another dedicated roundtable was held to learn of the perspective of maintainers of collaborative software projects on the shifting landscape of software maintenance in the age of agentic AI. Topics included the changing roles of the maintainers, the need for clear project contribution guidelines, and perspectives on the adoption of AI-assistance to aid in the increased burden of code review.

Over the course of the forum discussions, a document containing ``loose" guidelines for ``responsible AI-assisted coding" was shaped. The document presents a set of high-level, easily digestible guidelines that serve as thinking points and foundations for collaborations or projects to build upon when forming their own AI-assisted software guidelines. 
The areas of the document cover quality and trust, governance and accountability, skills and careers, environmental sustainability, and ethics and equity. 
Among other purposes, guidelines like these are intended as a way to introduce newcomers (e.g. Google Summer of Code students, beginner graduate students) to the often unsurfaced expectations and work-culture norms surrounding use of AI for coding in our fields.

\section{Proposed Training Curriculum}

The outcomes of the survey and the HSF forum suggest three initial conclusions: (i) there is a clear need for guidance, as approximately half of respondents reported that no collaboration guidance was available; (ii) responsible use constitutes a central training requirement; and (iii) fundamentals and guardrails must remain core components of the curriculum.

We propose the following design principles based on the preliminary needs assessment: 

\begin{itemize}

\item Teach AI as part of software engineering. AI-assisted coding should be introduced with concepts like testing, documentation, and software sustainability. 

\item Use realistic scientific workflows. Exercises should involve representative datasets and analysis patterns.

\item Preserve code ownership. Participants should be expected to understand and defend every change they submit. “The AI wrote it” cannot serve as an explanation for a design choice.

\item Require multiple forms of validation. Compilation and unit tests are necessary but insufficient. We need to discuss how to detect incorrect code and silent mistakes.

\end{itemize}

\subsection{Setup}


Software training is most effective when participants can begin exercises immediately. A complex setup process can discourage self-paced learners and delay the start of live events. Containers can provide a uniform environment with all required dependencies and data, while notebook interfaces such as JupyterLab and Marimo can present training material along with setup instructions and code.

GitHub Codespaces combines these features with AI functionality. It provides a browser-based VS Code environment built from a dev container configuration, requires no local installation, and supports Jupyter notebooks. Because each codespace is an isolated disposable environment, participants can let coding agents execute commands without exposing their own machines or credentials, in line with the principle of least privilege. The same configuration can also be run locally with Docker, avoiding reliance on a single vendor. A free GitHub account includes a limited Copilot quota sufficient for simple tasks, and verified students and educators have access to additional benefits. Since the material uses only open data and code, no private collaboration information is exposed.

Because the survey showed that learners cannot be assumed to have access to the same commercial service, we are exploring several options for the setup instructions: commercial subscriptions through vendor-provided extensions, open-source coding agents such as OpenCode\footnote{\url{https://opencode.ai/}} that support many providers, and, for live events, a common provider such as institution-hosted models or the National Research Platform~\citep{weitzel2025national}.

\subsection{Examples and exercises}

Following the pedagogical model established by the HSF Training community, adopted from The Carpentries, training materials must be problem-centered rather than purely content-oriented, draw upon existing coding experience, including learning from mistakes, and focus on tasks that have an immediate impact on their day-to-day research work~\citep{knowles1984action}. Accordingly, exercises will adopt a hands-on approach built around realistic, experiment-agnostic physics workflows. Rather than teaching prompt syntax in isolation, lessons will embed AI assistance into familiar scientific tasks using open datasets and standard tools from the existing curriculum, such as Python, ROOT, and Scikit-HEP.

Because LLMs are trained primarily on general-purpose and industrial codebases, they may suggest solutions without the context of the activity in HEP and NP. For example, a Python loop over events that is typically 10--100$\times$ slower than a columnar, memory-safe read with \texttt{uproot}~\citep{Pivarski_Uproot_2017} is meaningful for the scale of data sets handled by the experiments. Learners must recognise why domain-specific foundations remain essential when reviewing AI-generated code. Other examples draw on LHC Open Data resources~\citep{McCauley:2016xnp} for plotting and analysis tasks, using unit, integration, and functional tests as an automated harness to constrain and verify outputs.

\subsection{Lessons on adopting agentic tools in scientific workflows}
\label{sec:toolkit}

Building on best-practices discussions and the community-wide survey of training needs and risks, we are developing a dedicated, open-source module on LLMs for HEP and NP through community hackathons~\citep{hsf_llm_training}. Contributors translate survey priorities into modular chapters covering LLM fundamentals, sandboxing and safety, prompt engineering, testing and validation, and an agentic toolkit, hosted in pre-configured environments to reduce setup friction.
A chapter on prompt engineering teaches how to formulate clear prompts that improve output quality while minimizing token consumption and environmental impact. A chapter on safety is in preparation, exploring levels of sandboxing, including containers and \texttt{bubblewrap}, while stressing the proper handling of personally identifiable information and private code.

Two chapters focus on how researchers give autonomous coding tools the project-specific context they lack. A coding agent starts each session without knowledge of the repository it works in. It does not know, for example, that the input data directory must not be modified, how the full processing must be parallelized or that a plot must not be marked as approved. In HEP and NP such mistakes are costly and often silent. 
One lesson teaches how to use \texttt{AGENTS.md}\footnote{\url{https://agents.md/}} as a plain Markdown file at the root of a repository that many coding agents read at the start of every session, including information like how to run tests, which commands must not be executed, etc. In the exercise, learners give an agent the same task with and without the file and compare. The second lesson uses agent skills\footnote{\url{https://agentskills.io/specification}} to provide guidance needed only for one kind of task. A skill is a folder with a \texttt{SKILL.md} file and optional scripts. The agent first sees only the name and short description of each skill, and loads the full instructions only when a request matches. The worked example is a skill for publication plots whose bundled script takes the luminosity from the analysis configuration and refuses to combine data taken at different energies. Both lessons stress that these files are guidance, not guardrails. 

\begin{table}[h!]
\centering
\begin{tabular}{ll}
\hline
\textbf{Guidance} & \textbf{Where it belongs} \\
\hline
Input data must not be modified & \texttt{AGENTS.md} \\
Never change the condition to make a test pass & \texttt{AGENTS.md} \\
How to make the plots for the analysis note & Skill in the repository \\
The cutflow table in the analysis-note format & Skill in the repository \\
The integrated luminosity of each year & Analysis config, not from agent instructions \\
Passwords, tokens and grid proxies & Nowhere in the repository \\
\hline
\end{tabular}
\caption{Where guidance for a coding agent belongs, with examples from the analysis used in the lessons.}
\label{tab:where}
\end{table}

\section{Challenges}

There are many challenges to providing effective AI training that are yet to be resolved. Commercial services may require individual accounts, payment information, or institutional licenses. Open-weight models require suitable hardware and operational support. A training program must decide whether to provide a common platform, allow participants to bring their own LLM, or design exercises that can be completed with multiple tools. At the time of writing, we are exploring all possibilities, investigating the usage of free AI models like the ones provided by OpenRouter\footnote{\url{https://openrouter.ai/collections/free-models}} to ensure equity of learning opportunities.

AI tools evolve on timescales much shorter than other traditional tools. This creates a maintenance burden and risks making lessons obsolete. The curriculum should focus on the long-lived concepts rather details or specific implementation that  rapidly change. Maintenance of the material must be supported by Continuous Integration pipelines including tools like automatic link checking and code execution when appropriate. AI-assisted reviews, with agentic tools verifying the validity of the material, are also being explored as part of the regular maintenance~\citep{hsf_training_ai_maintenance}. 

Traditional learning exercises often rely on learners producing comparable results. When using LLMs, 
different learners may receive different outputs from the same prompt due to silent model updates, changes in the hidden system prompts, or simply the stochastic nature of the models. The assessment should focus on the process and expected outcome rather than exact code matching, and define a success criteria, like the requirement that a test pass, or numerical results agree with a reference value. It is also important to frequently remark that the learners should be able to explain the implementation.

\section{Conclusions}

AI-assisted software development is rapidly transforming how code is produced and maintained in HEP and NP. As code generation becomes inexpensive, the primary bottleneck in scientific computing shifts decisively from writing syntax to human review, verification, and ensuring physical correctness. Codebases must remain reliable and maintainable over multi-decade experimental timescales while relying heavily on early-career researchers on short-term appointments. Insights from the HSF community survey, reflecting the perspectives of experienced mentors, faculty, staff, and code maintainers, together with discussions in the HSF Forum on Responsible AI-Assisted Coding, reveal strong demand for practical guidance on responsible use, collaborative project norms, data privacy, and validation. While valuable experiment-specific initiatives and institutional policies are already emerging across laboratories and collaborations, these efforts remain fragmented and vary in infrastructure and model access. Consolidating and building upon these shared resources, supported by high-level, adaptable community guidelines, provides a more sustainable path forward than duplicating efforts across experiments.

Rather than establishing a parallel curriculum, responsible AI-assisted coding should be embedded directly into the established training ecosystems. In particular, the HSF Training activity can leverage its existing community of instructors and its hands-on, experiment-agnostic, and reusable pedagogical model. Effective training in this era must reinforce, rather than replace, core software fundamentals and domain-specific literacy, while shifting instructional emphasis toward problem framing, outcome-based evaluation, automated testing harnesses, and safe sandboxed execution. Above all, training must highlight human intellectual ownership and accountability in the usage of AI tools. As models, agentic workflows, and institutional policies continue to evolve, the HSF curriculum described in this work offers a foundation to help the HEP and NP community adopt AI responsibly.

Beyond productivity gains, the widespread adoption of agentic AI will reshape the role of the scientist over the long term. As code generation become increasingly automated, the researcher's role shifts from manual syntax implementation towards supervising autonomous tools, focusing on problem framing, system architecture, and domain expertise. In this environment, verification capacity and trust become the bottlenecks of discovery. Long-term career resilience, both within physics collaborations and in the broader scientific community, will increasingly favor specialists who combine physics and software development fundamentals with the ability to audit AI outputs. At the same time, automating entry-level tasks neglect the friction that creates expertise, and preserving human scientific judgment will be essential for future collaborations. By embedding how to direct and constrain autonomous agents responsibly into the existing training ecosystems like HSF and IRIS-HEP, the community can equip the next generation of researchers with the knowledge and skills that the AI-accelerated scientific activity will demand.

\section*{Conflict of Interest Statement}

The authors declare that the research was conducted in the absence of any commercial or financial relationships that could be construed as a potential conflict of interest.

\section*{Author Contributions}

All authors contributed equally to this work. Specifically, C.A., A.B., Q.C., A.Ch., C.D., M.H.V., A.M.B., A.R.T., and R.Sh. contributed equally to Conceptualization, Methodology, Formal Analysis, Writing Original Draft, and Writing, Review and Editing.

\section*{Acknowledgments}

HSF/IRIS-HEP trainings are supported by the National Science Foundation under Cooperative Agreement PHY-2323298 (IRIS-HEP). This work was supported by the U.S. Department of Energy under contract number DE-SC0012704. Work by C.D. is part of a project that has received funding from the European Research Council under the European Union's Horizon 2020 research and innovation program (Grant Agreement 101002463), and is part funded through the NetDRIVE Community Projects, which is supported by UKRI as part of the Digital Research Infrastructure programme (grant number UKRI910).

\bibliographystyle{Frontiers-Harvard}
\bibliography{bibliography}

\end{document}